\documentclass[11pt]{article}
\usepackage[margin=1in]{geometry}
\usepackage{amsmath,amssymb,amsthm}
\usepackage{booktabs}
\usepackage{hyperref}
\newtheorem{theorem}{Theorem}
\newtheorem{proposition}{Proposition}
\newcommand{\R}{\mathbb{R}}
\title{A counterexample to a conjecture on the global exponential stability\\ of linear-threshold networks}
\author{\c{S}erban Sab\u{a}u}
\date{December 2026}
\begin{document}
\maketitle

\begin{abstract}
For linear-threshold network dynamics $\dot x=-x+[Wx+d]_+$, Nozari and Cort\'es conjectured that the network has a unique globally exponentially stable equilibrium for every input $d$ if and only if $-I+W$ is totally Hurwitz, i.e., every principal submatrix of $-I+W$ is Hurwitz. We give a three-neuron network with rational weights and a rational constant input for which $-I+W$ is totally Hurwitz, the equilibrium is unique and locally exponentially stable, and yet there is an attracting periodic orbit that stays bounded away from the equilibrium. The hypotheses are verified in exact rational arithmetic, and the periodic orbit is certified with rigorous interval (ball) arithmetic. Hence total Hurwitzness is not sufficient for global exponential stability.
\end{abstract}

\section{The conjecture}
Consider the linear-threshold network \cite{NC-TAC,NC-ACC}
\begin{equation}\label{eq:ltn}
\tau\dot x=-x+[Wx+d]_0^m,\qquad 0\le x(0)\le m,
\end{equation}
with $W\in\R^{n\times n}$, $d\in\R^n$, $m\in\R^n_{>0}\cup\{\infty\mathbf 1_n\}$ and $[\cdot]_0^m=\min\{\max\{\cdot,0\},m\}$ applied componentwise. A matrix is \emph{totally Hurwitz} ($\mathcal H$) if all of its principal submatrices are Hurwitz. Nozari and Cort\'es \cite{NC-TAC} showed:
\begin{itemize}
\item the equilibrium is unique for every $d$ if and only if $I-W$ is a P-matrix;
\item local asymptotic stability for all $d$ requires $-I+W\in\mathcal H$;
\item if $W$ is totally $\mathcal L$-stable (a common quadratic Lyapunov function for all switched linear modes), then the network is globally exponentially stable (GES) relative to a unique equilibrium for every $d$ \cite[Thm.~IV.8(i)]{NC-TAC}.
\end{itemize}
They conjectured:

\medskip\noindent\textbf{Conjecture} (\cite[Conjecture IV.10]{NC-TAC}; \cite[Conjecture IV.7]{NC-ACC}). \emph{Assume $W$ satisfies Assumption~1 of \cite{NC-TAC}. The network \eqref{eq:ltn} has a unique GES equilibrium for all $d\in\R^n$ if and only if $-I+W\in\mathcal H$.}

\medskip
The conjecture is restated in the survey \cite{survey}. The ``only if'' direction is a theorem of \cite{NC-TAC}. We show that the ``if'' direction is false.

\section{The counterexample}
Take $n=3$, $\tau=1$, $m=\infty$, and
\begin{equation}\label{eq:W}
W=\begin{bmatrix}-57/10&-19/10&57/20\\19/5&19/20&57/20\\0&-19/5&19/20\end{bmatrix},\qquad
d=\begin{bmatrix}-9/10\\-14/5\\77/20\end{bmatrix}.
\end{equation}

\begin{proposition}\label{prop:hyp}
\begin{enumerate}
\item[(a)] $-I+W$ is totally Hurwitz.
\item[(b)] $I-W$ is a P-matrix, $\det W=-404681/4000\neq0$, and Assumption~1 of \cite{NC-TAC} holds.
\item[(c)] The unique equilibrium of \eqref{eq:ltn} is
\[
x^*=\Big(\tfrac{4333}{912742},\ \tfrac{456409}{456371},\ \tfrac{453483}{456371}\Big)^{\!\top},
\]
and $Wx^*+d=x^*$ has all components strictly positive. Hence $x^*$ lies in the interior of the region where all neurons are active. Since $-I+W$ is Hurwitz, $x^*$ is locally exponentially stable.
\end{enumerate}
\end{proposition}
\begin{proof}
(a) The characteristic polynomials of the principal submatrices of $-I+W$ have rational coefficients and are listed in Table~\ref{tab:charpoly}. Each is Hurwitz by the Routh--Hurwitz test; for the cubic, $a_1a_2-a_3=\tfrac{34}{5}\cdot\tfrac{7489}{400}-\tfrac{456371}{4000}>0$.

(b) All principal minors of $I-W$ are positive (exact computation). Each $\det(I-\Sigma W)$ appearing in Assumption~1 is either $1$ or a principal minor of $I-W$, hence nonzero.

(c) $x^*=(I-W)^{-1}d$ is computed exactly and has positive entries. Therefore $[Wx^*+d]_+=Wx^*+d=x^*$. Near $x^*$ the dynamics are $\dot x=(-I+W)x+d$. Uniqueness follows from (b) and \cite[Thm.~IV.1]{NC-TAC}.
\end{proof}

\begin{table}[h]
\centering
\begin{tabular}{lll}
\toprule
$J$ & characteristic polynomial of $(-I+W)_{JJ}$ & eigenvalues (numerical)\\
\midrule
$\{1\}$ & $s+67/10$ & $-6.7$\\
$\{2\},\{3\}$ & $s+1/20$ & $-0.05$\\
$\{1,2\}$ & $s^2+\tfrac{27}{4}s+\tfrac{1511}{200}$ & $-1.42,\ -5.33$\\
$\{1,3\}$ & $s^2+\tfrac{27}{4}s+\tfrac{67}{200}$ & $-0.05,\ -6.70$\\
$\{2,3\}$ & $s^2+\tfrac{1}{10}s+\tfrac{4333}{400}$ & $-0.05\pm3.291i$\\
$\{1,2,3\}$ & $s^3+\tfrac{34}{5}s^2+\tfrac{7489}{400}s+\tfrac{456371}{4000}$ & $-6.587,\ -0.106\pm4.160i$\\
\bottomrule
\end{tabular}
\caption{Principal submatrices of $-I+W$ (exact).}\label{tab:charpoly}
\end{table}

\section{An attracting periodic orbit}

\begin{theorem}\label{thm:main}
For $W,d$ in \eqref{eq:W}, the network \eqref{eq:ltn} has a nonconstant periodic orbit in $\R^3_{\ge0}$. The orbit is orbitally asymptotically stable, has period $T\in[1.88062,\,1.88064]$, and lies at distance greater than $0.3$ from $x^*$ at its crossing of the section $\Sigma$ defined below. Consequently $x^*$ is not globally attractive, and the network does not have a GES equilibrium for this $d$, although $-I+W$ is totally Hurwitz. Hence the ``if'' direction of the Conjecture is false.
\end{theorem}

\begin{proof}
\textbf{Section.} Let
\[
\Sigma=\{x:\ (Wx+d)_1=0\},
\]
parametrised exactly by $x(s)=p_0+s_1(1,-3,0)^\top+s_2(1,0,2)^\top$ with $p_0=(0,0,6/19)^\top$. We use crossings of $\Sigma$ in the direction from the region $\{(Wx+d)_1<0\}$ into $\{(Wx+d)_1>0\}$. Let $P$ denote the first-return map in the coordinates $s\in\R^2$.

\textbf{Exact flow formula.} In each region $\sigma\in\{0,1\}^3$ (the set of active neurons), \eqref{eq:ltn} is affine:
\[
\dot x=A_\sigma x+D_\sigma d,\qquad A_\sigma=-I+D_\sigma W,\qquad D_\sigma=\mathrm{diag}(\sigma).
\]
Each $A_\sigma$ is invertible, because its eigenvalues are $-1$ or eigenvalues of principal submatrices of $-I+W$. Hence $x(t)=x_\sigma+e^{A_\sigma t}(x(0)-x_\sigma)$, where $x_\sigma=-A_\sigma^{-1}D_\sigma d$ is rational.

\textbf{Certificate.} Let $c=(-0.2348018991955592792407544,\ 0.2654944161691461931485509)$ and let $B=c+[-r,r]^2$ with $r=10^{-8}$. Using ball arithmetic (Arb/FLINT, 160-bit precision) with rigorous enclosures of matrix exponentials over time intervals, we verify the following for every starting point $s\in B$.
\begin{enumerate}
\item[(i)] \emph{Region sequence.} The trajectory passes through the regions
\[
(1,1,1)\to(0,1,1)\to(0,1,0)\to(0,1,1)\to(0,0,1)\to(0,1,1)\to(1,1,1)
\]
and then returns to $\Sigma$. On each leg, all three pre-activations $(Wx+d)_j$ keep the region's signs until the exit time, which is enclosed in an interval $[t_{\rm lo},t_{\rm hi}]$. The exiting pre-activation changes sign within that interval and the others do not, so the first switching occurs through the predicted plane. Each crossing is transversal. On $\Sigma$ (at the returning points), $\tfrac{d}{dt}(Wx+d)_1=W_{1\cdot}\dot x$ lies in $3.9781\pm2\cdot10^{-5}$.
\item[(ii)] \emph{Self-map.} The vector field is continuous across switching planes, so the derivative of each leg's hitting map is $(I-f n^\top/(n^\top f))\,e^{A_\sigma T}$, where $T$ is the leg duration, $n^\top$ is the row of $W$ defining the exit plane, and $f$ is the vector field at the hitting point. We use these derivatives in a mean-value enclosure $P(B)\subset P(c)+DP(B)(B-c)$, where $|P(c)-c|<10^{-26}$. The enclosure gives $P(B)\subset c+[-6.3\cdot10^{-9},6.3\cdot10^{-9}]\times[-5.0\cdot10^{-9},5.0\cdot10^{-9}]\subset\mathrm{int}\,B$.
\item[(iii)] \emph{Contraction.} $\|DP(B)\|_\infty\le0.6215<1$.
\end{enumerate}
By (ii) and Brouwer's theorem, $P$ has a fixed point in $B$. By (iii) it is unique in $B$ and attracting. With the transversality in (i), the corresponding periodic orbit is orbitally asymptotically stable. The return time is enclosed in $1.88063\pm5\cdot10^{-6}$. The crossing point satisfies $x(c)\approx(0.0307,\,0.7044,\,0.8468)>0$ (indeed $x(B)>0$); since $\dot x_i\ge -x_i$ gives $x_i(t)\ge e^{-t}x_i(0)$, the whole orbit lies in $\R^3_{>0}$, and its distance from $x^*$ is approximately $0.331$. In particular, trajectories starting in the basin of this orbit do not converge to $x^*$.
\end{proof}

\paragraph{Remarks.}
The same certificate also succeeds for $d_1\in\{-21/20,\,-1,\,-17/20\}$, with $d_2,d_3$ unchanged. Since all inequalities in the certificate are strict, $P$ has a hyperbolic attracting fixed point, and all switchings are transversal, the attracting orbit persists for all $(W,d)$ in an open neighbourhood of \eqref{eq:W} (by the implicit function theorem), where total Hurwitzness and the P-matrix property also persist; its basin is open, hence of positive measure. Because the orbit is compact, the same orbit is a solution of \eqref{eq:ltn} for every finite $m$ whose entries exceed $\max_t (Wx(t)+d)_i$ along it, and $\tau>0$ only rescales time. The certificate code and its output are available from the author on request.

\section{Discussion}
Total Hurwitzness of $-I+W$, even together with uniqueness and local exponential stability of the equilibrium, does not guarantee global exponential stability of linear-threshold networks. The instability mechanism is related to the known fact that continuous piecewise-linear systems with Hurwitz linear pieces can be unstable \cite{CFPT06}.

\paragraph{Acknowledgment.} Computations were performed in exact rational and ball (interval) arithmetic. The author used AI-based assistants for editing and for independently re-checking computations; the author takes full responsibility for the content.

\end{document}